\documentclass[10pt,conference]{IEEEtran}

\usepackage{amsmath,amssymb,amsthm}
\usepackage{mathtools}
\usepackage{graphicx}
\usepackage{booktabs}
\usepackage{enumitem}
\usepackage{pgfplots}
\pgfplotsset{compat=1.18}
\usepackage{cite}
\usepackage[caption=false,font=footnotesize]{subfig}

\usepackage{url}
\newtheorem{theorem}{Theorem}
\newtheorem{lemma}{Lemma}
\newtheorem{corollary}{Corollary}
\newtheorem{proposition}{Proposition}

\newcommand{\E}{\mathbb{E}}
\newcommand{\R}{\mathbb{R}}
\newcommand{\N}{\mathbb{N}}
\newcommand{\X}{\mathcal{X}}
\newcommand{\Y}{\mathcal{Y}}
\newcommand{\D}{D}
\newcommand{\KT}{\mathrm{KT}}
\newcommand{\Dir}{\mathrm{Dirichlet}}

\begin{document}

\title{Sharper Capacity Bounds for the Multinomial Channel: Extended version}

\author{
\IEEEauthorblockN{Mohammadamin Baniasadi$^{\dagger}$, Antonino Favano$^{*}$, Luca Barletta$^{*}$, and Alex Dytso$^{**}$}
\IEEEauthorblockA{$^{\dagger}$University of California, Davis, USA, mbaniasadi@ucdavis.edu\\
$^{*}$Politecnico di Milano, Milan, Italy, \{antonino.favano, luca.barletta\}@polimi.it\\
$^{**}$Qualcomm Flarion Technologies, Bridgewater, USA, odytso2@gmail.com}
}

\maketitle
\thispagestyle{empty}

\begin{abstract}
We study the capacity of the multinomial channel, whose input is a probability vector on $k$ symbols and whose output is the count vector obtained from $n$ independent samples. We derive an exactly computable lower bound by evaluating mutual information under the symmetric Jeffreys input, and several upper bounds based on normalized maximum likelihood and a boundary-corrected Jeffreys mixture. The latter construction turns the asymptotic argument of Xie and Barron into an explicit finite-$n$ statement. For every $n,k\ge2$, even our simplest closed-form upper bound is strictly smaller than the KL-covering upper bound of Tang. For fixed $k$, our lower bound has the correct constant-order asymptotics, whereas Tang's lower bound loses a $\frac{k-1}{2}\log\log n$ term. 
\end{abstract}

\section{Introduction}
In this work we consider the multinomial channel. For this channel  the input  random vector $X=(X_1,\ldots,X_k)$ takes values on
\begin{equation}
 x=(x_1,\ldots,x_k)\in
\X_k:=\left\{u\in\R_+^k:\sum_{i=1}^k u_i=1\right\},
\end{equation}
for some integer $k\ge 2$
and the channel output  $Y=(Y_1,\ldots,Y_k)$ is supported on 
\begin{equation}
\Y_{n,k}:=\left\{y\in\N_0^k:\sum_{i=1}^k y_i=n\right\}.
\end{equation}
for some integer $n \ge 1$.  Here $\R_+:=[0,\infty)$ and $\N_0:=\{0,1,\ldots\}$. The channel transition law is
\begin{equation}\label{eq:channel}
P_{Y|X}(y|x)=\binom{n}{y_1,\ldots,y_k}\prod_{i=1}^k x_i^{y_i},
\qquad y\in\Y_{n,k},
\end{equation}
with $0^0=1$. The primary goal of this work is to study the capacity of this channel which is defined as:
\begin{equation}\label{eq:capacity}
C(n,k)=\sup_{P_X} I(X;Y),
\end{equation}
where the supremum is over all probability distributions on $\X_k$.

Finite-$n$ analysis is complicated by the boundary of the simplex $\X_k$.
If all input probabilities $(x_1, \ldots, x_k)$ are comfortably away from zero, then all
$k$ symbols are sufficiently sampled and the channel behaves like a
regular $(k-1)$-dimensional problem, leading naturally to a capacity
growth of about $\frac{k-1}{2}\log n$. Near a face of the simplex,
instead, one or more probabilities become very small, so the
corresponding symbols may appear only a few times. The channel then
behaves as if it had fewer effective parameters. Useful capacity bounds
must capture both regimes without losing sharpness near the boundary.

\subsection{Literature Review}
For the case of $k=2$ the multinomial channel reduces to a binomial channel that has several applications; the interested reader is referred to~\cite{favano2026binomial} and \cite{baniasadi2026binomialextended} for recent progress on the study of capacity-achieving distributions and capacity bounds. 

The multinomial model also arises in composite DNA storage, where a synthesized symbol is a composition vector and sequencing generates multinomial counts. The interested reader is referred to  \cite{TangCapBoundsBinomil,KobovichWeinberger2025Input,KobovichEtAl2025DeepDIVE} where these connections are discussed in detail. 

The multinomial channel can be equivalently formulated as follows: conditionally on $X=x$, let $Z_1,\ldots,Z_n$ be independent and identically distributed (i.i.d.) categorical samples with $P_{Z_t \mid X}(i \mid x) =x_i$. Then $Y_i=\sum_{t=1}^n\mathbf 1\{Z_t=i\}$, so $Y$ is the type, or count vector, of the sample. The same object therefore appears in communication through empirical frequencies and in the redundancy--capacity problem for universal coding of memoryless sources. Thus using this literature, for fixed $k$, classical redundancy theory identifies the asymptotic answer. In particular,  Xie and Barron \cite{xie1997minimax}, building on the Jeffreys-prior analysis of Clarke and Barron \cite{clarke1994jeffreys}, showed that
\begin{equation}\label{eq:asymptotic}
C(n,k)=\frac{k-1}{2}\log\frac{n}{2\pi e}
+\log\frac{\Gamma(1/2)^k}{\Gamma(k/2)}+o(1).
\end{equation}
This formula gives the leading term and the correct constant, but not firm bounds at a given $(n,k)$. A recent direct treatment by Tang \cite{TangCapBoundsBinomil} used KL-divergence covering and R\'enyi-divergence packing to obtain explicit nonasymptotic bounds. In the units used here, Tang's upper bound is
\begin{align}\label{eq:tang-upper}
U_{\rm T}(n,k)=\frac{k-1}{2}\log n+\log e
 +(k-1)\log\!\bigl(7\sqrt{k-1}\bigr),
\end{align}
and the corresponding lower bound is
\begin{equation}\label{eq:tang-lower}
L_{\rm T}(n,k)=\frac{k-1}{2}\log\frac{n}{4(k-1)\ln n}-1,
\qquad n,k\ge2.
\end{equation}

In addition to studying bounds, there has also been work on using numerical  algorithms to study capacity and capacity-achieving distribution of the multinomial channel \cite{KobovichWeinberger2025Input,KobovichEtAl2025DeepDIVE}.
\subsection{Outline and Contributions}

The goal of this paper is to close the gap between the asymptotically sharp theory and the finite-$n$ bounds that can actually be plotted and used. Our contributions are threefold. First, we evaluate exactly the mutual information generated by the symmetric Jeffreys input, reducing it to a one-dimensional finite sum. Second, normalized maximum likelihood (NML) gives a computable upper bound together with two explicit relaxations; remarkably, even the loosest closed-form upper bound is strictly below \eqref{eq:tang-upper} for every $n,k\ge2$. Third, we make the modified-Jeffreys construction of \cite{xie1997minimax} fully explicit, including finite-$n$ constants. The supporting estimates follow the strategy of \cite{xie1997minimax} but are rederived in Section \ref{sec:proofs} because the original asymptotic development suppresses constants needed here and contains minor typographical issues in intermediate formulas.

\subsection{Notation}
All logarithms $\log$ are base $2$, whereas $\ln$ denotes the natural logarithm. For two probability mass functions (pmf) $P$ and $Q$, relative entropy is denoted by
\begin{equation}
\D(P\|Q):=\sum_{\omega} P(\omega)\log\frac{P(\omega)}{Q(\omega)}.
\end{equation}
For $k\ge1$, set $A_k:=\log\bigl(\Gamma(1/2)^k/\Gamma(k/2)\bigr)$ and define the value of the $k$-dimensional Dirichlet integral
\begin{equation}
D_k(a_1,\ldots,a_k):=\frac{\prod_{j=1}^k\Gamma(a_j)}{\Gamma(a_1+\cdots+a_k)}.
\end{equation}
We write $B(a,b):=\Gamma(a)\Gamma(b)/\Gamma(a+b)$ for the beta function and $\psi(u):=\frac{d}{du}\ln\Gamma(u)$ for the digamma function.

\section{Preliminaries}
Our lower and upper bounds come from two complementary descriptions of capacity. A lower bound follows by choosing a convenient input law in \eqref{eq:capacity}; an upper bound follows by choosing a convenient output law in the information-radius characterization of channel capacity~\cite[Sec.~7.1, Th.~7.2]{CsiszarShields2004}
\begin{equation}\label{eq:duality}
C(n,k)=\inf_{Q_Y}\sup_{x\in\X_k}\D(P_{Y|X=x}\|Q_Y).
\end{equation}
The rest of the paper can be read as the search for good choices on the two sides of this duality.

The same Jeffreys--Dirichlet structure will be used on both sides of the capacity problem, so we collect the facts needed later.

\begin{proposition}\label{prop:jeffreys-facts}
Fix $n\ge1$ and $k\ge2$.
\begin{itemize}[leftmargin=*,nosep]
\item For the multinomial channel in \eqref{eq:channel}, viewed as a
parametric family indexed by the input probability vector
$x\in\X_k$, the Jeffreys prior on $x$ is the symmetric Dirichlet
distribution $X\sim\Dir(1/2,\ldots,1/2)$, with density
\begin{equation}\label{eq:jeffreys-density}
f_J(x)=\frac{\Gamma(k/2)}{\Gamma(1/2)^k}
\prod_{i=1}^k x_i^{-1/2},
\qquad x\in\X_k.
\end{equation}
For fixed $k$, this prior is asymptotically least favorable under relative-entropy risk.

\item Averaging the channel law in \eqref{eq:channel} with respect to $f_J$ gives the Jeffreys, or Krichevsky--Trofimov (KT), output mixture
\begin{align}
 Q_{k,n}^{\KT}(y)
 &:=\E\bigl[P_{Y|X}(y|X)\bigr]\notag\\
 &=\binom{n}{y_1,\ldots,y_k}
 \frac{D_k(y_1+1/2,\ldots,y_k+1/2)}{D_k(1/2,\ldots,1/2)}.\label{eq:KT}
\end{align}
Thus the induced output $Y=(Y_1,\ldots,Y_k)$ is Dirichlet--multinomial, and each coordinate is beta--binomial:
\begin{equation}\label{eq:beta-bin}
b_{n,k}(t):=\Pr[Y_i=t]
=\binom nt\frac{B\left(t+\frac12,n-t+\frac{k-1}{2}\right)}
{B\left(\frac12,\frac{k-1}{2}\right)},
\end{equation}
for $t=0,\ldots,n$;
\item The Jeffreys input satisfies
\begin{equation}\label{eq:dirichlet-moment}
\E[X_i\log X_i]
=\frac{\log e}{k}\left[\psi\!\left(\frac32\right)-\psi\!\left(\frac k2+1\right)\right].
\end{equation}
\end{itemize}
\end{proposition}

\begin{proof}
The Jeffreys-prior identity, its fixed-dimensional least-favorable property, and the KT construction are classical; see \cite{clarke1994jeffreys,xie1997minimax}. Integrating the multinomial law in \eqref{eq:channel} against \eqref{eq:jeffreys-density} and applying the Dirichlet integral gives \eqref{eq:KT}; \eqref{eq:beta-bin} follows from Dirichlet aggregation. Finally, differentiating
$\E[X_i^a]=\Gamma(k/2)\Gamma(a+1/2)/[\Gamma(1/2)\Gamma(a+k/2)]$
at $a=1$ gives \eqref{eq:dirichlet-moment}.
\end{proof}

For $k=1$, we use the natural convention that $Q_{1,n}^{\KT}$ is the point mass on the unique output $Y_1=n$. Proposition~\ref{prop:jeffreys-facts} will be used twice: conjugacy makes the lower bound explicit, while the KT representation supplies the basic auxiliary output distribution for the upper bound. Define, for $k\ge1$,
\begin{align}
K_k^{\KT}
&:=A_k+\left(\frac{2k-1}{2}+\frac{k(k-1)}{4}+\frac{1}{6k}\right)\log e,\label{eq:KKT}\\
\overline K_k
&:=\max\left\{K_k^{\KT},\frac{k-1}{2}\log(2\pi e)\right\}.\label{eq:Kbar}
\end{align}
The next lemma gives the two KT estimates needed later. The first is sharp enough to retain the asymptotic constant but requires an interior condition. The second is less sharp but uniform over the entire simplex; in Sec.~III-C we will apply it again to the $(k-1)$-symbol conditional problem that appears near a simplex boundary face.

\begin{lemma}\label{lem:JB}
Let $n\ge1$ and $k\ge1$.
\begin{enumerate}
\item If $k\ge2$, $x\in\X_k$, and $nx_i>2$ for all $i$, then
\begin{align}\label{eq:local}
&\left|\D(P_{Y|X=x}\|Q_{k,n}^{\KT})
-\frac{k-1}{2}\log\frac{n}{2\pi e}-A_k\right|\notag\\
&\hspace{7mm}\le
\left(\frac{k(k-1)}{3n}
+\frac{3}{2n}\sum_{i=1}^k\frac1{x_i}\right)\log e.
\end{align}
\item For every $x\in\X_k$,
\begin{equation}\label{eq:uniformKT}
\D(P_{Y|X=x}\|Q_{k,n}^{\KT})
\le \frac{k-1}{2}\log\frac{n}{2\pi e}+\overline K_k.
\end{equation}
\end{enumerate}
\end{lemma}
\begin{proof}[Proof sketch]
Starting from the Gamma-function representation of \eqref{eq:KT}, explicit Stirling remainder bounds separate the leading term $\frac{k-1}{2}\log(n/(2\pi e))+A_k$ from a finite-$n$ remainder. The only random pieces are the scalar output counts $Y_i$, for which reciprocal moments and $\E[Y_i\ln Y_i]$ admit uniform estimates. This yields \eqref{eq:local}. For \eqref{eq:uniformKT}, one first dominates the likelihood by its empirical maximum and then bounds the resulting regret directly. Full constants, including the treatment of zero counts, are deferred to Section \ref{sec:proofs}.
\end{proof}

\section{Main Results}
\subsection{An exact Jeffreys-input lower bound}
The properties summarized in Sec.~II suggest a natural finite-$n$ experiment: rather than optimizing over all input laws, transmit a random composition drawn from the Jeffreys prior. Asymptotic least favorability motivates the choice, while Dirichlet--multinomial conjugacy makes the resulting mutual information exactly computable. The next theorem reduces the apparently $k$-dimensional calculation to a scalar beta--binomial average.

\begin{theorem}\label{thm:LB}
For every $n\ge1$ and $k\ge2$,
\begin{align}
&C(n,k)\ge \underline C(n,k)
:=n\log e\left[\psi\!\left(\frac32\right)-\psi\!\left(\frac{k}{2}+1\right)\right]\notag\\
&\,+\log\frac{\Gamma(n+k/2)}{\Gamma(k/2)}+\frac{k}{2}\log\pi-k\sum_{t=0}^n b_{n,k}(t)\log\Gamma\!\left(t+\frac12\right),\label{eq:LB}
\end{align}
where $b_{n,k}$ is the beta--binomial pmf in \eqref{eq:beta-bin}.
\end{theorem}

\begin{proof}[Proof sketch]
Let $X\sim\Dir(1/2,\ldots,1/2)$. By Proposition~\ref{prop:jeffreys-facts}, the induced output is Dirichlet--multinomial, each coordinate $Y_i$ has pmf $b_{n,k}$, and \eqref{eq:dirichlet-moment} gives the required input expectation. Substituting \eqref{eq:KT} into the information density, the multinomial coefficient cancels. Exchangeability then reduces the remaining $k$ output expectations to the one-dimensional beta--binomial sum in \eqref{eq:LB}.
\end{proof}

The theorem is useful numerically because its cost grows only linearly with $n$ once the beta--binomial probabilities are generated recursively or in the log domain. More importantly, Proposition~\ref{prop:jeffreys-facts} explains why this choice retains the asymptotic constant that is lost by a packing argument. For fixed $k$,
\begin{equation}\label{eq:LBasymp}
\underline C(n,k)=\frac{k-1}{2}\log\frac{n}{2\pi e}+A_k+o(1).
\end{equation}
Combining \eqref{eq:LBasymp} with \eqref{eq:tang-lower} gives
\begin{equation}\label{eq:lower-improvement}
\underline C(n,k)-L_{\rm T}(n,k)
=\frac{k-1}{2}\log\log n+O_k(1).
\end{equation}
Thus the gain with respect to~\cite{TangCapBoundsBinomil} is not merely a better finite constant: for every fixed $k\ge2$, the difference between the two lower bounds diverges.

\subsection{NML capacity upper bounds valid for every $n$ and $k$}
For the capacity upper bound, it is useful to reverse the viewpoint. Given an observed type $y$, ask which input would have made it most likely. The answer is the empirical distribution $x_i=y_i/n$. Normalizing these pointwise maximum likelihoods produces the NML distribution, a standard universal-coding object that is especially convenient here because it immediately controls the information radius.

For $y\in\Y_{n,k}$ define
\begin{equation}\label{eq:S}
S_{n,k}:=\sum_{y\in\Y_{n,k}}\binom{n}{y_1,\ldots,y_k}
\prod_{i=1}^k\left(\frac{y_i}{n}\right)^{y_i}.
\end{equation}

\begin{theorem}\label{thm:NML}
For every $n\ge1$ and $k\ge2$,
\begin{equation}\label{eq:C0}
C(n,k)\le \overline C_0(n,k):=\log S_{n,k}.
\end{equation}
Moreover, $S_{n,k}$  requires $O(kn^2)$ arithmetic operations.
\end{theorem}

\begin{proof}[Proof sketch]
Set $M(y):=\max_{x\in\X_k}P_{Y|X}(y|x)$. The NML output distribution is $Q_{\rm NML}(y):=M(y)/S_{n,k}$. Since $P_{Y|X}(y|x)\le M(y)$ pointwise,
\begin{equation}
\D(P_{Y|X=x}\|Q_{\rm NML})\le\log S_{n,k}
\end{equation}
for every $x$. Equation \eqref{eq:duality} proves \eqref{eq:C0}. For computation, use
\begin{equation}\label{eq:generating}
S_{n,k}=\frac{n!}{n^n}[z^n]
\left(\sum_{j=0}^n\frac{j^j}{j!}z^j\right)^k,
\end{equation}
where $[z^n]f(z)$ denotes the coefficient of $z^n$ in $f(z)$ and $0^0=1$. Repeated truncated convolutions of the coefficient vectors give the stated complexity.
\end{proof}

The exact NML sum $S_{n,k}$ is already tractable for the blocklengths considered in Sec.~\ref{sec:numerical}. When an entirely closed-form expression is preferable, we can upper-bound it by grouping output types according to the number of observed symbols. This support-size decomposition preserves much of the multinomial geometry while removing the combinatorial sum.

\begin{corollary}\label{cor:closed}
For every $n\ge1$ and $k\ge2$,
\begin{align}
C(n,k)&\le\overline C_0(n,k)\le\overline C_1(n,k)\le\overline C_2(n,k),\label{eq:chain}\\
\overline C_1(n,k)
&:=\log\!\sum_{m=1}^{\min(k,n)}\binom{k}{m}
\frac{m\sqrt\pi}{2^{(m-1)/2}\Gamma(m/2)}n^{(m-1)/2},\label{eq:C1}\\
\overline C_2(n,k)
&:=(k-1)\log(1+\sqrt n)+\log k+\frac12\log\frac\pi2.\label{eq:C2}
\end{align}
\end{corollary}

\begin{proof}[Proof sketch]
Condition on the support size $m:=|\{i:y_i>0\}|$ and apply  Stirling bounds to the maximized likelihood. For $m\ge2$, comparison with a Dirichlet integral gives
\begin{equation}
\sum_{\substack{y_1+\cdots+y_m=n\\y_i\ge1}}\frac1{\sqrt{y_1\cdots y_m}}
\le \frac{\pi^{m/2}}{\Gamma(m/2+1)}\frac{m^2}{2}n^{m/2-1}.
\end{equation}
The case $m=1$ is treated separately and equals $n^{-1/2}$. This yields \eqref{eq:C1}. Bounding its coefficient by $m\sqrt{\pi/2}$ and using $\binom{k}{m}m=k\binom{k-1}{m-1}$ reduces the remaining sum to a binomial expansion, giving \eqref{eq:C2}.
\end{proof}

A useful feature of the bound hierarchy in \eqref{eq:chain} is that the easiest member to evaluate, $\overline C_2$, is also strong enough to establish a uniform comparison with the best previously available direct upper bound $U_{\rm T}$ by Tang.

\begin{proposition}\label{prop:tang}
For every $n,k\ge2$,
\begin{equation}\label{eq:strict}
\overline C_0(n,k)\le\overline C_1(n,k)\le\overline C_2(n,k)<U_{\rm T}(n,k).
\end{equation}
\end{proposition}

\begin{proof}
Using $\log(1+\sqrt n)=\frac12\log n+\log(1+n^{-1/2})$,
\begin{equation}\label{eq:diff}
U_{\rm T}-\overline C_2
=\log\frac{e\sqrt{2/\pi}}{k}
 +(k-1)\log\frac{7\sqrt{k-1}}{1+n^{-1/2}}.
\end{equation}
Since $n\ge2$ implies $1+n^{-1/2}<2$, while $\log k\le k-1$ for $k\ge2$, the right-hand side of \eqref{eq:diff} is larger than
\begin{equation}
\log e-\frac12\log\frac\pi2
 +(k-1)\left(\log\frac72-1\right)>0.
\end{equation}
\end{proof}

The NML-based bounds in \eqref{eq:chain} are designed for useful finite-$n$ computation, but they do not provide the exact constant in \eqref{eq:asymptotic}. To obtain that constant, the simplex boundary must be handled more delicately, as shown next.

\subsection{An explicit modified-Jeffreys upper bound}
Consider a boundary point with $x_i=O(1/n)$. Then, symbol $i$ appears only $O(1)$ times in the channel output, while the remaining samples behave essentially as a $(k-1)$-symbol problem. The effective parameter dimension has fallen from $k-1$ to $k-2$, saving roughly $\frac12\log n$ in redundancy. A good auxiliary distribution should exploit this dimension drop rather than pay the full interior penalty everywhere.

Following this idea, we mix the full $k$-letter Jeffreys distribution with $k$ face-corrected components. In component $i$, the potentially rare symbol is assigned probability $a=c/n$, while the remaining $k-1$ symbols are described by their own KT mixture. The parameter $c>2$ sets the width $c/n$ of the boundary strips, and $\alpha\in(0,1)$ is the total mixture weight assigned to the $k$ corrections. Define
\begin{align}
E_{k,c,n}
&:=\left(\frac{k(k-1)}{3n}+\frac{3k}{2c}\right)\log e,\label{eq:E}\\
M_k(\alpha,c)
&:=\log\frac{k}{\alpha}+2c\log e+\overline K_{k-1}-A_k
-\log\frac1{1-\alpha},\label{eq:M}\\
N_k(\alpha,c)
&:=\left\lceil\max\left\{2c,\;2\pi e\,2^{2M_k(\alpha,c)}\right\}\right\rceil.
\label{eq:N}
\end{align}

\begin{theorem}\label{thm:modified}
For every $n\ge N_k(\alpha,c)$,
\begin{equation}\label{eq:modified-bound}
C(n,k)\le \frac{k-1}{2}\log\frac{n}{2\pi e}+A_k
+\log\frac1{1-\alpha}+E_{k,c,n}.
\end{equation}
\end{theorem}

\begin{proof}[Proof sketch]
Put $a=c/n$. For each $i\in\{1,\ldots,k\}$, define the face-corrected output distribution, for $y\in\Y_{n,k}$, by
\begin{align}
 Q_{i,n}^{(c)}(y)
 &:=\binom{n}{y_1,\ldots,y_k}
 a^{y_i}(1-a)^{n-y_i}
 \frac{D_{k-1}((y_j+\frac12)_{j\ne i})}{D_{k-1}(\frac12,\ldots,\frac12)},
\end{align}
and set
\begin{equation}
Q_{n,\alpha,c}(y)
=(1-\alpha)Q_{k,n}^{\KT}(y)+\frac{\alpha}{k}\sum_{i=1}^k Q_{i,n}^{(c)}(y).
\end{equation}
By \eqref{eq:duality}, it suffices to bound
$\D(P_{Y|X=x}\|Q_{n,\alpha,c})$ uniformly in $x$. If every $x_i>c/n$, the full Jeffreys component has weight $1-\alpha$, and \eqref{eq:local} gives the right-hand side of \eqref{eq:modified-bound}. If instead $x_i\le c/n$, use component $i$. Write
$x^{-i}:=(x_j/(1-x_i))_{j\ne i}\in\X_{k-1}$ and
$d_2(u\|v):=\D(\mathrm{Bern}(u)\|\mathrm{Bern}(v))$.
Let $Y^{-i}:=(Y_j)_{j\ne i}$. Splitting the count $Y_i$ from the remaining output counts and applying the chain rule gives
\begin{align}
&\D(P_{Y|X=x}\|Q_{i,n}^{(c)})
=n d_2(x_i\|a)\notag\\
&\qquad+\E\!\left[
\D\!\left(P_{Y^{-i}|Y_i,X=x}\middle\|Q_{k-1,n-Y_i}^{\KT}\right)\right].\label{eq:face-chain}
\end{align}
Conditioned on $Y_i=t<n$, the vector $Y^{-i}$ is the output of a $(k-1)$-symbol multinomial channel with  $n-t$ trials and input $x^{-i}$. Hence the uniform part of Lemma~\ref{lem:JB}, applied with $n$ replaced by $n-t$ and $k$ by $k-1$, gives
\begin{equation}
\D\!\left(P_{Y^{-i}|Y_i=t,X=x}\middle\|Q_{k-1,n-t}^{\KT}\right)
\le \frac{k-2}{2}\log\frac{n}{2\pi e}+\overline K_{k-1},
\end{equation}
where we used $n-t\le n$; when $t=n$, the reduced output is deterministic and the divergence is zero. Since $n\ge N_k(\alpha,c)\ge2c$, we have $a\le1/2$; for $x_i\le a$, the Bernoulli term in \eqref{eq:face-chain} is at most $2c\log e$. The resulting $(k-2)$-dimensional redundancy leaves exactly a $\frac12\log n$ saving, which pays for the constant mixture penalty once $n\ge N_k(\alpha,c)$. Thus every boundary strip is no worse than the interior region.
\end{proof}

The theorem also clarifies why the boundary does not change the
fixed-$k$ asymptotic constant. In the interior of the simplex
$\X_k$, all $k$ probabilities are active and the problem has
$k-1$ effective parameters, which gives the usual Jeffreys
redundancy term. Near a boundary face, one probability is small
and the remaining samples are effectively governed by a
$(k-1)$-symbol model with only $k-2$ free parameters. The resulting
reduction of roughly $\frac12\log n$ is sufficient to compensate
for the extra penalty incurred by selecting the corresponding
face-corrected component.

\begin{figure*}[!t]
\centering
\IfFileExists{Figures/capacity_itw.tex}{%
  \input{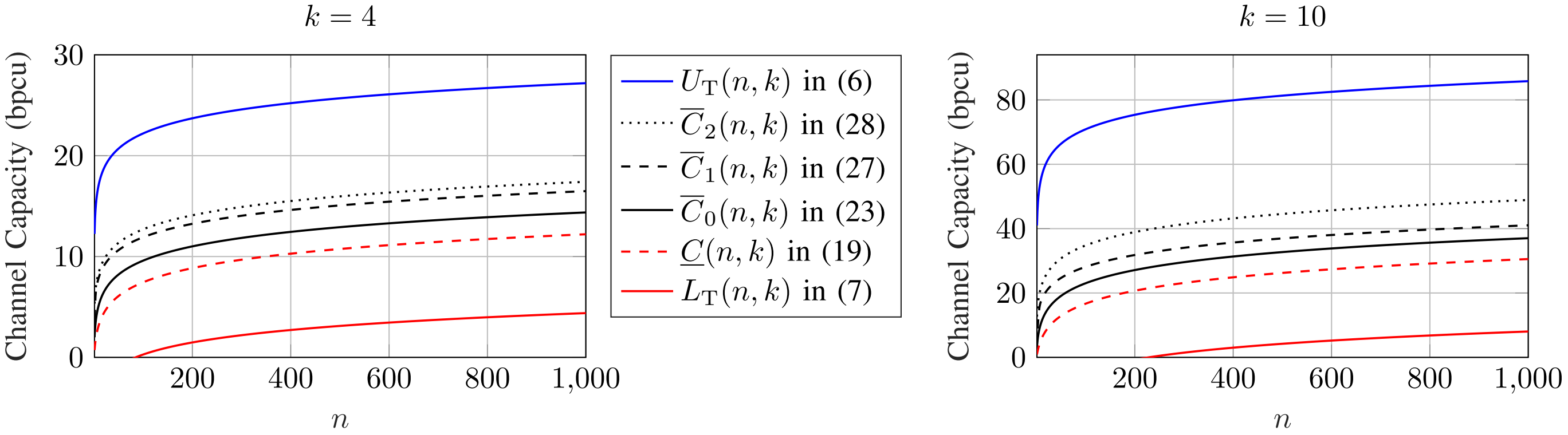}%
}{%
  \fbox{\parbox[c][4.0cm][c]{0.94\textwidth}{\centering
  Insert \texttt{Figures/capacity\_itw.tex} and the accompanying data files here.}}%
}
\caption{Capacity bounds versus $n$ for $k=4$ and $k=10$. All curves are expressed in bits.}
\label{fig:capacity}
\end{figure*}

\begin{corollary}\label{cor:asymp}
For every fixed $k\ge2$ and every $\varepsilon>0$, there exists $n_0(k,\varepsilon)$ such that, for all $n\ge n_0(k,\varepsilon)$,
\begin{equation}
C(n,k)\le \frac{k-1}{2}\log\frac{n}{2\pi e}+A_k+\varepsilon.
\end{equation}
\end{corollary}

\begin{proof}
Choose $\alpha$ small enough that $\log(1/(1-\alpha))<\varepsilon/3$, then choose $c$ large enough that $(3k/(2c))\log e<\varepsilon/3$. Finally take $n$ larger than $N_k(\alpha,c)$ and large enough that $k(k-1)\log e/(3n)<\varepsilon/3$.
\end{proof}

Together with \eqref{eq:LBasymp}, Corollary~\ref{cor:asymp} recovers \eqref{eq:asymptotic}. Its role here is to show exactly how large $n$ must be for a prescribed choice of finite-$n$ constants. The threshold $n_0(k,\varepsilon)$ is conservative; for moderate $n$, the NML bounds \eqref{eq:C0}--\eqref{eq:C2} are much more effective numerically.

\section{Numerical Results} \label{sec:numerical}
Figure~\ref{fig:capacity} compares the proposed bounds with Tang's bounds for two representative alphabet sizes. 

The upper-bound picture is particularly clean. Proposition~\ref{prop:tang} explains why all three proposed upper bounds remain below the KL-covering bound throughout the figure. The exact NML curve $\overline C_0$ is the tightest of the three, $\overline C_1$ trades a modest loss for an explicit finite sum over support sizes, and $\overline C_2$ is a one-line closed form. Thus the hierarchy provides a direct accuracy--simplicity tradeoff without changing the proof principle.

The lower-bound improvement is of a different nature. The Jeffreys-input bound does not merely improve a constant: it removes the $\frac{k-1}{2}\log\log n$ penalty in \eqref{eq:tang-lower}. This explains the visibly increasing separation from Tang's packing bound as $n$ grows. For $k=2$, \eqref{eq:C0} reduces to the binomial NML bound, while \eqref{eq:LB} evaluates the beta--binomial reference mutual information without the additional relaxation used in \cite{favano2026binomial}.

Table~\ref{tab:n1000} makes the practical effect of these improvements explicit at $n=1000$. We compare the strongest proposed finite-$n$ bounds $[\underline C,\overline C_0]$ with the previous direct bounds $[L_{\rm T},U_{\rm T}]$ by Tang \cite{TangCapBoundsBinomil}. For $k=4$, the uncertainty interval shrinks from $22.802$ to $2.164$ bits; for $k=10$, it shrinks from $77.786$ to $6.485$ bits. 

\begin{table}[t]
\centering
\caption{Finite-$n$ bounds at $n=1000$ (measured in bits).}
\label{tab:n1000}
\setlength{\tabcolsep}{3.8pt}
\begin{tabular}{c@{\hspace{7pt}}cc@{\hspace{7pt}}cc}
\toprule
$k$ & $[\underline C,\overline C_0]$ & $\overline{C}_0 - \underline{C}$  & $[L_{\rm T},U_{\rm T}]$ & $U_{\rm T} - L_{\rm T}$\\
\midrule
4  & $[12.207,14.371]$ & $2.164$ & $[4.389,27.191]$ & $22.802$\\
10 & $[30.545,37.030]$ & $6.485$ & $[8.034,85.820]$ & $77.786$\\
\bottomrule
\end{tabular}
\end{table}

\subsection{Computation and interpretation}
An important practical point is that the two strongest finite-$n$ bounds do not require any optimization over probability measures on the simplex. The lower bound can be evaluated in $O(n)$ operations once the beta--binomial masses are available. In particular, the probabilities in \eqref{eq:beta-bin} satisfy the recursion
\begin{equation}
\frac{b_{n,k}(t+1)}{b_{n,k}(t)}
=\frac{n-t}{t+1}\,\frac{t+1/2}{n-t-1+(k-1)/2}.
\end{equation}
For $t=0,\ldots,n-1$, the whole sum can be generated without repeated evaluations of beta functions. In implementations, initializing $b_{n,k}(0)$ in the log domain avoids underflow for large $n$. The NML upper bound is similarly constructive: \eqref{eq:generating} reduces its evaluation to $k$ truncated polynomial convolutions. Thus, for fixed or moderate $k$, both upper and lower bounds are straightforward to compute even when a direct search over input distributions would be cumbersome.

There is also a conceptual reason to retain both approaches. NML assigns each output type the largest likelihood attainable by any input and then normalizes. This pointwise construction explains its strong finite-$n$ performance, but pays a worst-case fitting cost at every output. The modified Jeffreys mixture instead approximates the channel family in KL divergence using a single probabilistic model. Although more delicate near the simplex boundary, its face corrections recover the exact asymptotic constant. Thus, \eqref{eq:C0} is the sharper computational tool in the range shown in Fig.~\ref{fig:capacity}, whereas Theorem~\ref{thm:modified} reveals the underlying asymptotic geometry.

Finally, the threshold $N_k(\alpha,c)$ in Theorem~\ref{thm:modified} is conservative and should be viewed as a proof certificate rather than as a numerical switching point. Optimizing $\alpha$ and $c$, or using nested face corrections, may improve constants. However, the NML bounds are much tighter at moderate $n$.
\section{Proofs}\label{sec:proofs}
This section provides the full proofs of the results for which only proof sketches were given above. 

\subsection{Proof of Lemma~\ref{lem:JB}}
We first record three elementary estimates used in the proof.

\paragraph{Robbins--Stirling remainder}
For every $u>0$, Binet's formula gives
\begin{equation}\label{eq:proof-stirling}
\ln\Gamma(u)=\left(u-\frac12\right)\ln u-u+\frac12\ln(2\pi)+\mu(u),
\end{equation}
where
\begin{equation}
0<\mu(u)<\frac{1}{12u}.
\end{equation}
Indeed,
\begin{equation}
\mu(u)=2\int_0^\infty\frac{\arctan(t/u)}{e^{2\pi t}-1}\,dt,
\end{equation}
and $0<\arctan(t/u)<t/u$ together with
$\int_0^\infty v/(e^v-1)\,dv=\pi^2/6$ gives the stated bound.

\paragraph{Two binomial estimates}
Let $T\sim\mathrm{Binomial}(n,p)$ with $p\in(0,1]$.  Then
\begin{equation}\label{eq:proof-reciprocal}
\E\!\left[\frac{1}{T+1}\right]
=\frac{1-(1-p)^{n+1}}{(n+1)p}
\le \frac{1}{np}.
\end{equation}
Moreover, if $np>2$, then
\begin{equation}\label{eq:proof-TlogT}
-\frac{1}{6np}
\le
\E[T\ln T]-np\ln(np)-\frac{1-p}{2}
\le \frac{1}{np},
\end{equation}
where $0\ln0:=0$.  To prove \eqref{eq:proof-reciprocal}, use
$(t+1)^{-1}\binom nt=(n+1)^{-1}\binom{n+1}{t+1}$ and sum the binomial expansion.  For \eqref{eq:proof-TlogT}, put $\nu=np$ and use, for $y\ge0$ and $z>0$,
\begin{align}
y\ln y
&\ge z\ln z+(y-z)(1+\ln z)+\frac{(y-z)^2}{2z}-\frac{(y-z)^3}{6z^2},\label{eq:proof-scalar-lower}\\
y\ln y
&\le z\ln z+(y-z)(1+\ln z) \nonumber \\
&+\frac{(y-z)^2}{2z}-\frac{(y-z)^3}{6z^2}+\frac{(y-z)^4}{3z^3}.\label{eq:proof-scalar-upper}
\end{align}
The first inequality follows after setting $s=(y-z)/z$ from
$(1+s)\ln(1+s)\ge s+s^2/2-s^3/6$ for $s\ge-1$; the second follows similarly from the corresponding fourth-order upper bound.  Applying \eqref{eq:proof-scalar-lower}--\eqref{eq:proof-scalar-upper} with $y=T$ and $z=\nu$, and using
\begin{align}
\E(T-\nu)^2&=\nu(1-p),\\
\E(T-\nu)^3&=\nu(1-p)(1-2p),\\
\E(T-\nu)^4&=3\nu^2(1-p)^2+\nu(1-p)(1-6p(1-p)),
\end{align}
gives \eqref{eq:proof-TlogT}; for the upper bound, $\nu>2$ implies $1/(3\nu^2)\le1/(6\nu)$, and retaining the signs of the third- and fourth-order terms yields the stated $1/\nu$ remainder.

We will also use
\begin{equation}\label{eq:proof-halfstep}
\frac12-\frac{1}{2np}
\le
\E\!\left[T\ln\left(1+\frac{1}{2T}\right)\right]
\le \frac12,
\end{equation}
with the summand interpreted as zero at $T=0$.  The upper bound follows from $\ln(1+u)\le u$.  For the lower bound,
\begin{equation}
x\ln\left(1+\frac{1}{2x}\right)\ge \frac12-\frac{1}{2x+2},\qquad x\ge0,
\end{equation}
which, after setting $u=1/(2x+1)$, follows from
$\ln(1+u)\ge u/(1+u)$.  Taking expectations and using \eqref{eq:proof-reciprocal} proves \eqref{eq:proof-halfstep}.

\paragraph{Proof of Lemma~\ref{lem:JB}(1)}
Fix $k\ge2$ and $x\in\X_k$ with $nx_i>2$ for all $i$.  Work first with natural logarithms and denote the corresponding divergence by $D_e$.  Since the multinomial coefficient cancels between \eqref{eq:channel} and \eqref{eq:KT},
\begin{align}
\label{eq:proof-D-decomp}
D_e(P_{Y|X=x}\|Q_{k,n}^{\KT})
&=\sum_{i=1}^k nx_i\ln x_i \nonumber \\
&-\E\ln D_k(Y_1+1/2,\ldots,Y_k+1/2) \nonumber \\
&+\ln D_k(1/2,\ldots,1/2).
\end{align}
Applying \eqref{eq:proof-stirling} to every Gamma function in the Dirichlet integral gives
\begin{align}
\label{eq:proof-dirichlet-stirling}
&\E\ln D_k(Y_1+1/2,\ldots,Y_k+1/2)= \nonumber \\
&\frac{k-1}{2}\ln(2\pi)
+\sum_{i=1}^k\E\!\left[Y_i\ln\left(Y_i+\frac12\right)\right] \nonumber \\
&-\left(n+\frac{k-1}{2}\right)\ln\left(n+\frac{k}{2}\right)+R,
\end{align}
where
\begin{equation}
R=\E\!\left[\sum_{i=1}^k\mu(Y_i+1/2)-\mu(n+k/2)\right].
\end{equation}
Each marginal $Y_i$ is $\mathrm{Binomial}(n,x_i)$.  Hence \eqref{eq:proof-reciprocal} and the bound on $\mu$ imply
\begin{equation}\label{eq:proof-R}
-\frac{1}{12n}\le R\le \frac{1}{6n}\sum_{i=1}^k\frac1{x_i}.
\end{equation}
Next,
\begin{equation}
Y_i\ln\left(Y_i+\frac12\right)
=Y_i\ln Y_i+Y_i\ln\left(1+\frac{1}{2Y_i}\right).
\end{equation}
Combining \eqref{eq:proof-TlogT} and \eqref{eq:proof-halfstep}, summing over $i$, and using $\sum_i x_i=1$, gives
\begin{align}
-\frac{2}{3n}\sum_{i=1}^k\frac1{x_i}
&\le
\sum_{i=1}^k\E\!\left[Y_i\ln\left(Y_i+\frac12\right)\right]\nonumber \\
&-\sum_{i=1}^k nx_i\ln(nx_i)-\left(k-\frac12\right) \\
&\le \frac1n\sum_{i=1}^k\frac1{x_i}.\label{eq:proof-A}
\end{align}
Finally, with $a=k/2$ and $b=(k-1)/2$,
\begin{align}
&\left|\left(n+b\right)\ln(n+a)-\left(n\ln n+b\ln n+a\right)\right| \le \frac{k(k-1)}{4n}.\label{eq:proof-B}
\end{align}
Indeed, the expression inside the absolute value is
$(n+b)\ln(1+a/n)-a$; the upper bound follows from $\ln(1+u)\le u$, while the lower bound follows from $\ln(1+u)\ge u/(1+u)$.

Substituting \eqref{eq:proof-dirichlet-stirling} into \eqref{eq:proof-D-decomp}, and using \eqref{eq:proof-R}--\eqref{eq:proof-B}, yields
\begin{align}
&\left|
D_e(P_{Y|X=x}\|Q_{k,n}^{\KT})
-\frac{k-1}{2}\ln\frac{n}{2\pi e}
-\ln\frac{\Gamma(1/2)^k}{\Gamma(k/2)}
\right|\notag\\
&\hspace{18mm}\le
\frac{k(k-1)}{3n}+\frac{3}{2n}\sum_{i=1}^k\frac1{x_i}.
\end{align}
Multiplying by $\log e=1/\ln2$ converts natural-log units to bits and proves \eqref{eq:local}.

\paragraph{Proof of Lemma~\ref{lem:JB}(2)}
The case $k=1$ is immediate because both distributions are point masses.  Assume $k\ge2$.  For a fixed output $y\in\Y_{n,k}$, let $\widehat x_i=y_i/n$.  Since $P_{Y|X=x}(y|x)\le P_{Y|X=\widehat x}(y|\widehat x)$ for every $x\in\X_k$,
\begin{align}
&\D(P_{Y|X=x}\|Q_{k,n}^{\KT})\le \nonumber \\ 
& \max_{y\in\Y_{n,k}}
\log\frac{\prod_{i=1}^k(y_i/n)^{y_i}}
{D_k(y_1+1/2,\ldots,y_k+1/2)/D_k(1/2,\ldots,1/2)}.\label{eq:proof-MLE-reduction}
\end{align}
Again use natural logarithms temporarily.  For a count vector $y$, the logarithm of the ratio in \eqref{eq:proof-MLE-reduction} is
\begin{align}
R(y)
&=\sum_{i=1}^k y_i\ln\frac{y_i}{n}
-\sum_{i=1}^k\ln\Gamma(y_i+1/2) \nonumber \\
&+\ln\Gamma(n+k/2)
+\ln\frac{\Gamma(1/2)^k}{\Gamma(k/2)}.
\end{align}
From \eqref{eq:proof-stirling}, for every integer $y_i\ge0$,
\begin{equation}
\ln\Gamma(y_i+1/2)
\ge \frac12\ln(2\pi)+y_i\ln y_i-y_i-\frac12,
\end{equation}
where $0\ln0=0$, while
\begin{align}
\ln\Gamma(n+k/2)
&\le \frac12\ln(2\pi)
+\left(n+\frac{k-1}{2}\right)\ln\left(n+\frac{k}{2}\right) \nonumber \\
&-n-\frac{k}{2}+\frac{1}{6k}.
\end{align}
Therefore
\begin{align}
R(y)
&\le \left(n+\frac{k-1}{2}\right)\ln\left(n+\frac{k}{2}\right)-n\ln n \nonumber \\
&-\frac{k-1}{2}\ln(2\pi)
+\ln\frac{\Gamma(1/2)^k}{\Gamma(k/2)}+\frac{1}{6k}.
\end{align}
Since $\ln(1+u)\le u$,
\begin{align}
\left(n+\frac{k-1}{2}\right)\ln\left(n+\frac{k}{2}\right)-n\ln n
&\le \frac{k-1}{2}\ln n+\frac{k}{2} \notag \\
& \quad +\frac{k(k-1)}{4}.
\end{align}
Consequently,
\begin{align}
R(y)
&\le \frac{k-1}{2}\ln\frac{n}{2\pi e}
+\ln\frac{\Gamma(1/2)^k}{\Gamma(k/2)}
+\frac{2k-1}{2}\nonumber \\
&+\frac{k(k-1)}{4}+\frac{1}{6k}.
\end{align}
Converting to bits gives
\begin{align}
\D(P_{Y|X=x}\|Q_{k,n}^{\KT})
 &\le\frac{k-1}{2}\log\frac{n}{2\pi e}+K_k^{\KT}\\ 
&\le \frac{k-1}{2}\log\frac{n}{2\pi e}+\overline K_k,
\end{align}
which is \eqref{eq:uniformKT}.

\subsection{Proof of Theorem~\ref{thm:LB}}
Let $X\sim\Dir(1/2,\ldots,1/2)$ and let $Y$ be the corresponding channel output.  By Proposition~\ref{prop:jeffreys-facts}, the induced output law is $Q_{k,n}^{\KT}$, so
\begin{equation}
C(n,k)\ge I(X;Y)=\E\!\left[\log\frac{P_{Y|X}(Y|X)}{Q_{k,n}^{\KT}(Y)}\right].
\end{equation}
Using \eqref{eq:channel} and \eqref{eq:KT}, the multinomial coefficient cancels and
\begin{align}
\label{eq:proof-LB-density}
\log\frac{P_{Y|X}(Y|X)}{Q_{k,n}^{\KT}(Y)}
&=\sum_{i=1}^kY_i\log X_i
+\log\frac{\Gamma(n+k/2)}{\Gamma(k/2)}\nonumber \\
&+\frac{k}{2}\log\pi
-\sum_{i=1}^k\log\Gamma(Y_i+1/2).
\end{align}
Conditionally on $X$, $\E[Y_i|X]=nX_i$.  Hence, by \eqref{eq:dirichlet-moment},
\begin{align}
\E\!\left[\sum_{i=1}^kY_i\log X_i\right]
&=n\sum_{i=1}^k\E[X_i\log X_i]\notag\\
&=n\log e\left[\psi\!\left(\frac32\right)-\psi\!\left(\frac{k}{2}+1\right)\right].\label{eq:proof-LB-first}
\end{align}
Moreover, the coordinates of the Dirichlet--multinomial output are exchangeable, and each marginal has pmf $b_{n,k}$ in \eqref{eq:beta-bin}.  Therefore
\begin{equation}
\E\!\left[\sum_{i=1}^k\log\Gamma(Y_i+1/2)\right]
=k\sum_{t=0}^n b_{n,k}(t)\log\Gamma(t+1/2).\label{eq:proof-LB-second}
\end{equation}
Substituting \eqref{eq:proof-LB-first} and \eqref{eq:proof-LB-second} into the expectation of \eqref{eq:proof-LB-density} gives exactly \eqref{eq:LB}.

\subsection{Proof of Theorem~\ref{thm:NML}}
For $y\in\Y_{n,k}$, define
\begin{equation}
M(y):=\max_{x\in\X_k}P_{Y|X}(y|x).
\end{equation}
The multinomial coefficient does not depend on $x$, so maximizing the likelihood is equivalent to maximizing $\sum_i y_i\log x_i$ over the simplex.  The Lagrange multiplier conditions give
\begin{equation}
x_i^*=\frac{y_i}{n},\qquad i=1,\ldots,k,
\end{equation}
with the usual convention for zero counts.  Thus
\begin{equation}
M(y)=\binom{n}{y_1,\ldots,y_k}\prod_{i=1}^k\left(\frac{y_i}{n}\right)^{y_i}.
\end{equation}
Consequently, $S_{n,k}$ in \eqref{eq:S} equals $\sum_yM(y)$ and
\begin{equation}
Q_{\rm NML}(y):=\frac{M(y)}{S_{n,k}}
\end{equation}
is a pmf.  Since $P_{Y|X}(y|x)\le M(y)$ pointwise,
\begin{align}
\D(P_{Y|X=x}\|Q_{\rm NML})
&=\sum_yP_{Y|X}(y|x)\log\frac{S_{n,k}P_{Y|X}(y|x)}{M(y)} \nonumber \\
&\le \log S_{n,k}.
\end{align}
Taking the supremum over $x$ and then using \eqref{eq:duality} proves \eqref{eq:C0}.

For the computational representation, write
\begin{align}
S_{n,k}
&=\frac{n!}{n^n}
\sum_{y_1+\cdots+y_k=n}\prod_{i=1}^k\frac{y_i^{y_i}}{y_i!}.
\end{align}
The multinomial Cauchy-product identity therefore gives \eqref{eq:generating}.  Starting with the coefficient vector of $\sum_{j=0}^n j^jz^j/j!$ and multiplying successively by this polynomial while truncating after degree $n$ requires $O(n^2)$ arithmetic operations per multiplication and hence $O(kn^2)$ operations in total.

\subsection{Proof of Corollary~\ref{cor:closed}}
Starting from the expression for $S_{n,k}$ in \eqref{eq:S}, group count vectors by their support size
\begin{equation}
m=|\{i:y_i>0\}|.
\end{equation}
For a fixed support of size $m$, Robbins--Stirling bounds imply
\begin{equation}\label{eq:proof-maxlike}
M(y)\le \frac{\sqrt n}{(2\pi)^{(m-1)/2}}\frac{1}{\sqrt{y_1\cdots y_m}},
\end{equation}
where $y_1,\ldots,y_m$ denote the positive components.  Hence
\begin{equation}\label{eq:proof-S-support}
S_{n,k}\le\sum_{m=1}^{\min(k,n)}\binom{k}{m}
\frac{\sqrt n}{(2\pi)^{(m-1)/2}}\Xi_m(n),
\end{equation}
where
\begin{equation}
\Xi_m(n):=\sum_{\substack{y_1+\cdots+y_m=n\\y_i\ge1}}\frac1{\sqrt{y_1\cdots y_m}}.
\end{equation}
For $m=1$, $\Xi_1(n)=n^{-1/2}$.  For $m\ge2$, associate with every admissible $y$ the unit box
$\mathcal R(y)=\prod_{i=1}^m[y_i-1,y_i]$.  If $t\in\mathcal R(y)$, then $t_i\le y_i$ and therefore
\begin{equation}
\frac1{\sqrt{y_1\cdots y_m}}
\le \frac1{\sqrt{t_1\cdots t_m}}.
\end{equation}
The boxes are disjoint up to boundaries and are contained in
$\{t_i\ge0:n-m\le\sum_i t_i\le n\}$.  Thus
\begin{align}
\Xi_m(n)
&\le \int_{\substack{t_i\ge0\\n-m\le\sum_i t_i\le n}}
\prod_{i=1}^m t_i^{-1/2}\,dt\notag\\
&=\frac{\pi^{m/2}}{\Gamma(m/2+1)}
\left(n^{m/2}-(n-m)^{m/2}\right).
\end{align}
Since $m\ge2$, the mean value theorem gives
\begin{equation}
 n^{m/2}-(n-m)^{m/2}
\le \frac{m^2}{2}n^{m/2-1}.
\end{equation}
Therefore, for all $m\ge1$,
\begin{equation}\label{eq:proof-Xi}
\Xi_m(n)\le
\frac{\pi^{m/2}}{\Gamma(m/2+1)}\frac{m^2}{2}n^{m/2-1},
\end{equation}
where the $m=1$ case holds with equality after simplification.  Substituting \eqref{eq:proof-Xi} into \eqref{eq:proof-S-support} and using $\Gamma(m/2+1)=(m/2)\Gamma(m/2)$ gives
\begin{equation}
S_{n,k}\le\sum_{m=1}^{\min(k,n)}\binom{k}{m}
\frac{m\sqrt\pi}{2^{(m-1)/2}\Gamma(m/2)}n^{(m-1)/2}.
\end{equation}
Taking logarithms proves $\overline C_0\le\overline C_1$.

For the second relaxation, extend the sum to $m=k$ and use
\begin{equation}
\frac{m\sqrt\pi}{2^{(m-1)/2}\Gamma(m/2)}\le m\sqrt{\frac\pi2},\qquad m\ge1.
\end{equation}
Then
\begin{align}
S_{n,k}
&\le \sqrt{\frac\pi2}\sum_{m=1}^k\binom{k}{m}m n^{(m-1)/2}\notag\\
&=k\sqrt{\frac\pi2}\sum_{r=0}^{k-1}\binom{k-1}{r}n^{r/2}\notag\\
&=k\sqrt{\frac\pi2}(1+\sqrt n)^{k-1}.
\end{align}
Taking logarithms proves $\overline C_1\le\overline C_2$, and together with Theorem~\ref{thm:NML} this gives \eqref{eq:chain}.

\subsection{Proof of Theorem~\ref{thm:modified}}
Put $a=c/n$ and define the regions
\begin{align}
R_0 &:=\{x\in\X_k:x_i>c/n\ \text{for all }i\},\\ 
R_i &:=\{x\in\X_k:x_i\le c/n\},\quad i=1,\ldots,k.
\end{align}
These sets cover $\X_k$.  We use the auxiliary output distribution $Q_{n,\alpha,c}$ defined in the proof sketch of Theorem~\ref{thm:modified}.  Each $Q_{i,n}^{(c)}$ is a pmf: first draw $Y_i\sim\mathrm{Binomial}(n,a)$ and, conditional on $Y_i=t$, draw the remaining $k-1$ counts according to the $(k-1)$-symbol KT output distribution with blocklength $n-t$.

\paragraph{Interior region}
If $x\in R_0$, then $nx_i>c>2$ for every $i$ and
\begin{equation}
Q_{n,\alpha,c}(y)\ge(1-\alpha)Q_{k,n}^{\KT}(y).
\end{equation}
Therefore Lemma~\ref{lem:JB}(1) and $\sum_i1/x_i<kn/c$ give
\begin{align}
\D(P_{Y|X=x}\|Q_{n,\alpha,c})
&\le \log\frac1{1-\alpha}+\D(P_{Y|X=x}\|Q_{k,n}^{\KT})\notag\\
&\le \frac{k-1}{2}\log\frac{n}{2\pi e}+A_k
+\log\frac1{1-\alpha} \notag \\
&\quad +E_{k,c,n}.\label{eq:proof-interior}
\end{align}

\paragraph{Boundary strips}
Suppose $x\in R_i$ for some $i$.  Since
$Q_{n,\alpha,c}(y)\ge(\alpha/k)Q_{i,n}^{(c)}(y)$,
\begin{equation}\label{eq:proof-boundary-mixture}
\D(P_{Y|X=x}\|Q_{n,\alpha,c})
\le \log\frac{k}{\alpha}+\D(P_{Y|X=x}\|Q_{i,n}^{(c)}).
\end{equation}
Write
\begin{equation}
x^{-i}:=\left(\frac{x_j}{1-x_i}\right)_{j\ne i}\in\X_{k-1}.
\end{equation}
Under $P_{Y|X=x}$, $Y_i\sim\mathrm{Binomial}(n,x_i)$ and, conditionally on $Y_i=t$, the remaining counts are multinomial with $n-t$ trials and parameter $x^{-i}$.  Under $Q_{i,n}^{(c)}$, the corresponding marginal is $\mathrm{Binomial}(n,a)$ and the conditional law of the remaining counts is $Q_{k-1,n-t}^{\KT}$.  The chain rule for relative entropy therefore gives
\begin{align}
\D(P_{Y|X=x}\|Q_{i,n}^{(c)})
&=n d_2(x_i\|a)
\notag\\
&\quad+\E\!\left[
\D\!\left(P_{Y^{-i}|Y_i,X=x}\middle\|Q_{k-1,n-Y_i}^{\KT}\right)
\right],\label{eq:proof-face-chain}
\end{align}
where
\begin{equation}
d_2(u\|v):=u\log\frac uv+(1-u)\log\frac{1-u}{1-v}.
\end{equation}
Because $n\ge N_k(\alpha,c)\ge2c$, we have $a\le1/2$.  On $0\le u\le a$, the function $d_2(u\|a)$ is decreasing, since
\begin{equation}
\frac{d}{du}d_2(u\|a)=\log\frac{u(1-a)}{a(1-u)}\le0.
\end{equation}
Hence
\begin{align}
nd_2(x_i\|a)
&\le nd_2(0\|a)
=n\log\frac1{1-a}
\le 2c\log e,\label{eq:proof-binary}
\end{align}
where the last inequality follows from $-\ln(1-u)\le2u$ for $u\in[0,1/2]$.

For any realized $Y_i=t$, Lemma~\ref{lem:JB}(2), applied to the $(k-1)$-symbol channel with blocklength $n-t$, gives
\begin{equation}
\D\!\left(P_{Y^{-i}|Y_i=t,X=x}\middle\|Q_{k-1,n-t}^{\KT}\right)
\le \frac{k-2}{2}\log\frac{n}{2\pi e}+\overline K_{k-1}.
\end{equation}
For $t=n$ the reduced output is deterministic and the divergence is zero, so the same bound remains valid.  Combining this with \eqref{eq:proof-boundary-mixture}--\eqref{eq:proof-binary} yields
\begin{align}
\D(P_{Y|X=x}\|Q_{n,\alpha,c})
&\le \log\frac{k}{\alpha}+2c\log e
\notag \\
& \quad +\frac{k-2}{2}\log\frac{n}{2\pi e}+\overline K_{k-1}.\label{eq:proof-boundary-precompare}
\end{align}
By the definition of $N_k(\alpha,c)$, $n\ge N_k(\alpha,c)$ implies
\begin{equation}
\frac12\log\frac{n}{2\pi e}\ge M_k(\alpha,c).
\end{equation}
Using \eqref{eq:M}, this is exactly the inequality
\begin{align}
&\log\frac{k}{\alpha}+2c\log e+\overline K_{k-1}
+\frac{k-2}{2}\log\frac{n}{2\pi e}
\le \nonumber \\
&\frac{k-1}{2}\log\frac{n}{2\pi e}+A_k+\log\frac1{1-\alpha}.
\end{align}
Together with \eqref{eq:proof-boundary-precompare}, it follows that every boundary point satisfies
\begin{align}
\D(P_{Y|X=x}\|Q_{n,\alpha,c})
&\le
\frac{k-1}{2}\log\frac{n}{2\pi e}+A_k \notag \\
& \quad +\log\frac1{1-\alpha}+E_{k,c,n}.
\end{align}
Combining this with the interior estimate \eqref{eq:proof-interior} proves the bound uniformly over $x\in\X_k$.  Finally, applying the information-radius characterization \eqref{eq:duality} to the particular output distribution $Q_{n,\alpha,c}$ proves \eqref{eq:modified-bound}.

\section{Conclusion}
We derived finite-$n$ capacity bounds of the multinomial channel connecting computable capacity bounds with Jeffreys-prior asymptotics. The Jeffreys input yields an exact one-dimensional lower bound and removes Tang's $\log\log n$ loss; a normalized maximum likelihood approach gives three upper bounds uniformly tighter than Tang's, while a boundary-corrected Jeffreys mixture recovers the sharp fixed-$k$ constant. An interesting
direction for future work is to characterize the capacity when $n$
and $k$ grow jointly, particularly in the regime $k=\Theta(n)$.
Such a regime is relevant, for example, to universal compression
of memoryless sources over large alphabets, where the alphabet size
may scale with the blocklength~\cite{OrlitskySanthanam2004}.

\bibliographystyle{IEEEtran}
\bibliography{biblio}

\end{document}